\documentclass{aa}

\usepackage{lmodern}
\usepackage{graphicx}
\usepackage{booktabs}
\usepackage{journals}

\usepackage{hyperref}

\newcommand{\kms}{\mathrm{km\,s^{-1}}}
\newcommand{\uasyr}{\mu\mathrm{as\,yr^{-1}}}
\newcommand{\mb}{M_{\rm bind}}

\begin{document}
\title{Implications of Gaia DR4 proper motions for the dynamics of the Local Group}
\titlerunning{Gaia DR4 proper motions and Local Group dynamics}

\author{Till Sawala\inst{1}\corrauth{till.sawala@helsinki.fi}
        \and Jenni H\"akkinen\inst{1,2}
        \and Kaneli Kivek\"as\inst{1}}

\institute{Department of Physics, University of Helsinki,
           Gustaf H\"allstr\"omin katu 2, FI-00014 Helsinki, Finland
           \and
           Institute for Computational Cosmology, Department of Physics,
           Durham University, South Road, Durham DH1 3LE, United Kingdom}
           
\abstract{For the past two decades, measurements of the proper motion of the Andromeda galaxy (M31) have constrained its velocity relative to the Milky Way (MW) and informed reconstructions of the formation and the future fate of the Local Group. At their central values, the fiducial proper motions from the fourth Gaia data release (DR4) imply a transverse speed of $181\,\kms$ and a total speed of $214\,\kms$ for M31 relative to the MW disc. Here, we consider their consequences for Local Group dynamics. Applying a correction for the reflex motion of the MW disc relative to the outer halo and propagating the observational uncertainties, we derive a Local Group mass of $1.14\times10^{13}\,M_\odot$ from the classical Timing Argument and a median minimum mass of $5.4\times10^{12}\,M_\odot$ for a bound MW--M31 orbit, both significantly higher than the total Local Group mass inferred from individual measurements. We also report a significantly increased scatter in the local Hubble flow, a preference for an inverted MW--M31 mass ratio, and an inconsistency between the mass inferred from the local Hubble flow and the dynamical mass. These tensions share a common kinematic input, the large transverse velocity implied by the fiducial M31 proper motion. We conclude that, unless the fiducial DR4 proper motions for M31 contain substantial errors, we are required to revisit fundamental assumptions about the mass and the dynamics of the Local Group in the standard cosmological paradigm.}

\maketitle

\nolinenumbers

\section{Introduction}
The dynamics of the Local Group (LG) are largely determined by the relative positions and motions of its two most massive galaxies, the Milky Way (MW) and the Andromeda galaxy (M31), and their respective dark matter haloes. Measurements of the heliocentric distance and sky coordinates of M31's centre, its line-of-sight velocity, and the motion of the Sun relative to the Galactic centre are each possible with percent-level accuracy. However, determining the transverse velocity and hence the full velocity vector requires highly accurate proper-motion measurements over multi-year baselines.

Early estimates of M31's transverse motion drew on LG barycentric kinematics \citep{ein}, satellite velocities \citep{VanderMarel-2008,Salomon2016}, and the survival of M33's disc along its past orbit \citep{Loeb-2005}. The first direct measurement used two epochs of Hubble Space Telescope (HST) observations of three fields in M31. Correcting for internal motions, \citet{Sohn-2012} and \citet{VanderMarel-2012} derived a centre-of-mass motion consistent with a nearly radial orbit, with $v_t=17.0\,\kms$ and a $1\sigma$ upper limit of $34.3\,\kms$. Subsequent combinations with Gaia DR2 measurements allowed for a larger transverse velocity of $57^{+35}_{-31}\,\kms$ \citep{VanderMarel-2019}. \citet{Salomon-2021} used young blue stars for their fiducial Gaia EDR3 measurement (with astrometry identical to DR3). Examining red and blue stars separately, \citet{Rusterucci2024} concluded that the DR3 systematic uncertainties could be comparable to the inferred motion itself. \citet{wu25} argued that those uncertainties could be resolved by separating the five- and six-parameter astrometric solutions and correcting their zero points, obtaining $(\mu_{\alpha *},\mu_\delta)=(45.9\pm8.1,-20.5\pm6.6)\,\uasyr$ for their preferred sample from Gaia DR3.

The most recent measurements of M31's proper motions come from Gaia DR4, which improves on the astrometry of earlier releases. The fiducial M31 proper motions are $(\mu_{\alpha *},\mu_\delta)=(19^{+2+1}_{-7-2},-68^{+2+5}_{-17-4})\,\uasyr$ \citep{dr4}, where the first and second errors in each component are the statistical and systematic uncertainties, respectively.

Throughout this work, we adopt the HST Cepheid distance to M31 of $761\pm11$~kpc \citep{m31cep}, as in \citet{future}, a heliocentric line-of-sight velocity of $-301\pm1\,\kms$ \citep{Courteau1999,VanderMarel-2008}, and a distance of $8.20\pm0.05$~kpc from the Sun to the Galactic centre. The adopted solar distance is consistent with the geometric determination of $8.178\pm0.013\,\mathrm{(stat.)}\pm0.022\,\mathrm{(sys.)}$~kpc from the orbit of S2 \citep{gravityR}. For the Sun's motion relative to the Galactic centre, we use $(U,V,W)=(10.6\pm1.2,247\pm4,7.6\pm0.7)\,\kms$ \citep{reid,Salomon-2021}, with $U$ towards the Galactic centre and $V$ including Galactic rotation.

\begin{figure}[t]
\centering\includegraphics[width=\columnwidth]{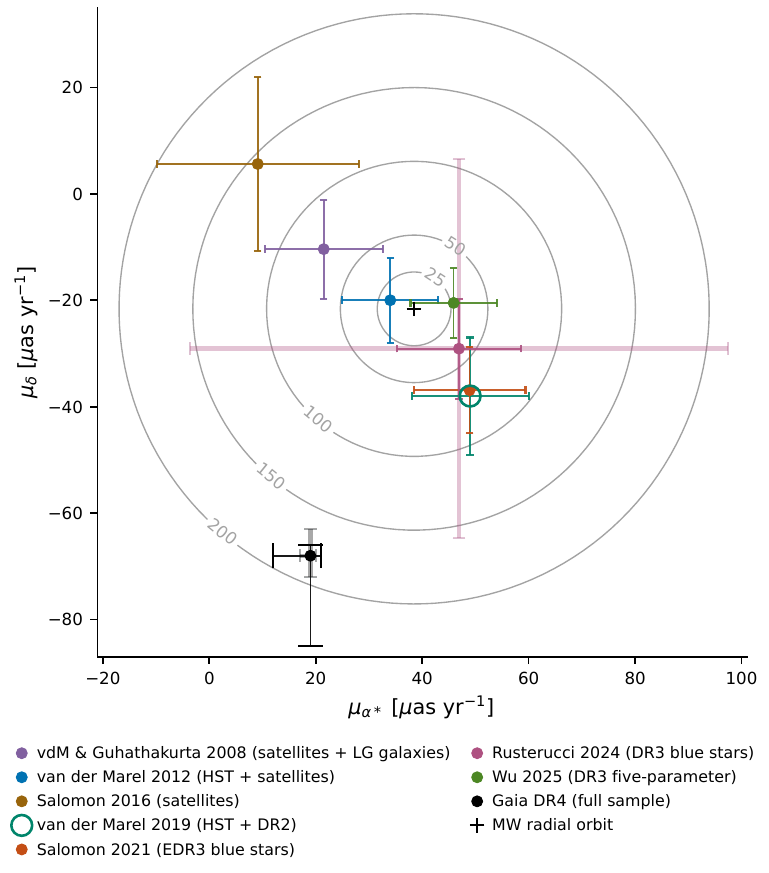}
\caption{Heliocentric proper motions of M31 by various sources and methods. Thin bars give the quoted statistical errors, and the lighter bars show separately reported systematic ranges for \citet{Rusterucci2024} and Gaia DR4. The 2008 and 2016 satellite estimates are indirect. The 2012 and 2019 combinations share the same HST data. The open circle distinguishes the latter from the nearly identical \citet{Salomon-2021} point. The black point at the bottom is the fiducial Gaia DR4 sample. The cross at the centre denotes a Galactocentric radial orbit, and the grey circles denote Galactocentric $v_t=[25, 50, 100, 150, 200]$ in $\kms$ (both without accounting for the MW reflex motion).}
\label{fig:overview}
\end{figure}

Figure~\ref{fig:overview} compares the observed proper motions of M31. The cross indicates a radial Galactocentric orbit, corresponding to a proper motion of $(38.5,-21.6)\,\uasyr$. We denote the relative velocity vector by $\boldsymbol v$, its signed radial component by $v_r$ (negative for approach), and the magnitude of its transverse component by $v_t$. The velocity magnitude is $v=|\boldsymbol v|=(v_r^2+v_t^2)^{1/2}$. The circles show contours of constant Galactocentric $v_t$. For M31, the fiducial DR4 proper motions imply a Galactocentric transverse velocity of $v_t = 181\,\kms$ and a velocity magnitude of $v = 214\,\kms$, significantly higher than most previous estimates even before accounting for the Galaxy's reflex motion. With the observational errors propagated, the median transverse velocity is $195\,\kms$, with a central 68\% interval of $170$--$243\,\kms$. The corresponding median velocity magnitude is $226\,\kms$.

In this work, we consider implications of these proper motions for the dynamics and mass of the LG. We first derive the relative velocity in the halo-centric frame, accounting for the reflex motion of the Galactic disc. We then apply the classical Timing Argument to derive the implied total mass of the LG (Section~\ref{sec:TA}), and we derive the lower limit for the LG mass assuming only gravitational boundedness (Section~\ref{sec:bound}). We also consider the implications for the intrinsic dispersion of the local Hubble flow and the mass inferred from a fit to the flow (Section~\ref{sec:Hubble}). We conclude by discussing the compatibility of the DR4 proper motions with the LG dynamics in the standard cosmological model.

\begin{figure*}[t]
\centering
\includegraphics[width=\textwidth]{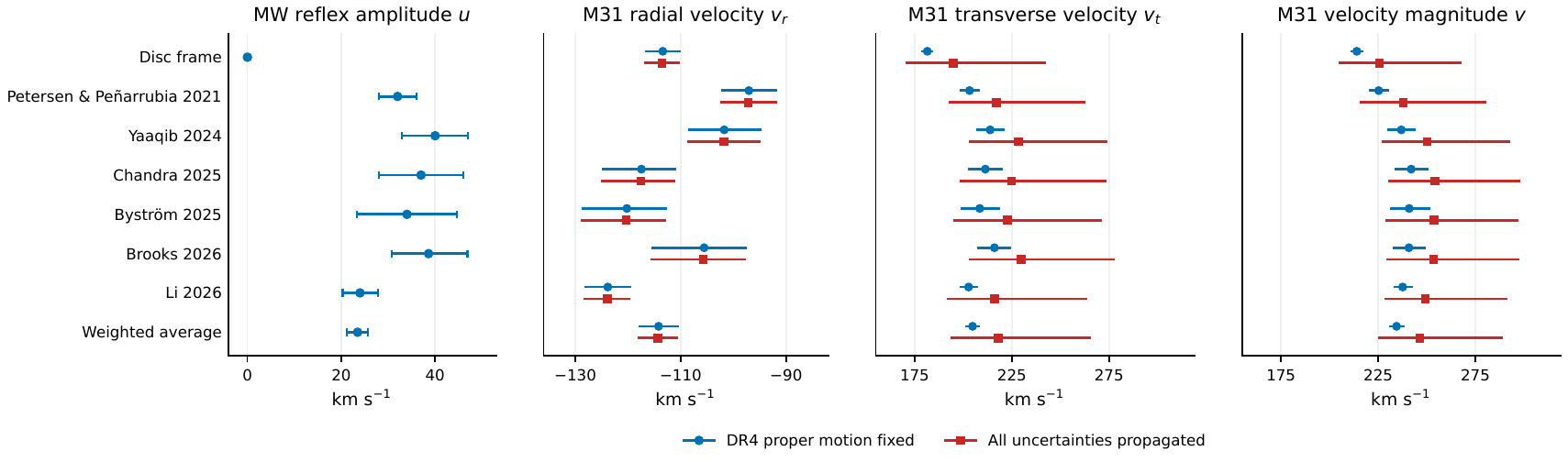}
\caption{Effect of the MW reflex motion on the M31 velocity inferred from the fiducial Gaia DR4 proper motions. The left panel shows the amplitude of the disc motion relative to the halo tracer population and its reported uncertainty for each study. In the panels for $v_r$, $v_t$, and $v$, blue bars and circles give the median and central 68\% interval with the M31 proper motion fixed at $(19,-68)\,\uasyr$. Red squares and bars also include its reported statistical and systematic errors. Both calculations propagate errors in the distance, solar position and velocity, line-of-sight velocity, and reflex motion (except in the first row, which uses the MW disc frame). The final row uses the inverse-covariance weighted mean of the six Cartesian corrections.}
\label{fig:reflex}
\end{figure*}

\begin{table*}[t]
\caption{MW disc motion relative to outer-halo tracers and the resulting M31 velocities for the full Gaia DR4 sample.}\label{tab:reflex}
\centering
\small\setlength{\tabcolsep}{2.4pt}
\resizebox{\textwidth}{!}{%
\begin{tabular}{lrrrcrrr}
\toprule
 & \multicolumn{3}{c}{MW reflex measurement} & Central inputs & \multicolumn{3}{c}{All uncertainties propagated}\\
\cmidrule(lr){2-4}\cmidrule(lr){5-5}\cmidrule(l){6-8}
Study & $u$ & $l_{\rm apex}$ & $b_{\rm apex}$ & $v_r,\ v_t,\ v$ & $v_r$ & $v_t$ & $v$\\
 & ($\kms$) & (deg) & (deg) & \multicolumn{4}{c}{($\kms$)}\\
\midrule
Disc frame & $0$ & --- & --- & $-113,\,181,\,214$ & $-114\,[-117,-110]$ & $195\,[170,243]$ & $226\,[204,268]$ \\
\citet{pp} & $32\pm4$ & $56\pm9$ & $-34^{+10}_{-9}$ & $-97,\,204,\,226$ & $-97\,[-102,-92]$ & $217\,[192,263]$ & $238\,[215,281]$ \\
\citet{yaaqib} & $40\pm7$ & $38\pm11$ & $-37^{+11}_{-10}$ & $-101,\,215,\,238$ & $-102\,[-109,-95]$ & $228\,[203,274]$ & $250\,[227,293]$ \\
\citet{chandra} & $37\pm9$ & $-80\pm18$ & $-59^{+11}_{-9}$ & $-118,\,212,\,243$ & $-118\,[-125,-111]$ & $225\,[198,274]$ & $254\,[230,298]$ \\
\citet{bystrom} & $34\pm10.6$ & $-72.7\pm21.2$ & $-52.9\pm12.6$ & $-122,\,210,\,243$ & $-120\,[-129,-113]$ & $223\,[195,271]$ & $254\,[229,297]$ \\
\citet{brooks} & $38.6^{+8.3}_{-7.8}$ & $-20^{+58.4}_{-51}$ & $-75.9^{+20.5}_{-7}$ & $-107,\,218,\,243$ & $-106\,[-116,-98]$ & $230\,[203,278]$ & $254\,[229,298]$ \\
\citet{li26} & $24^{+3.8}_{-3.7}$ & $-34.8^{+7.9}_{-7.8}$ & $-37.8^{+5.9}_{-7}$ & $-124,\,203,\,238$ & $-124\,[-128,-120]$ & $216\,[191,264]$ & $249\,[228,292]$ \\
Weighted average & $23.5\pm2.2$ & $-7.3^{+8.5}_{-8.6}$ & $-55^{+4.8}_{-4.7}$ & $-114,\,205,\,234$ & $-114\,[-118,-110]$ & $218\,[194,265]$ & $246\,[225,289]$ \\
\bottomrule
\end{tabular}}
\tablefoot{The reflex amplitude is $u=|\boldsymbol u|$, where $\boldsymbol u$ is the disc velocity relative to the tracers. $l_{\rm apex}$ and $b_{\rm apex}$ are the Galactic longitude and latitude that specify its direction. For the weighted average, the reflex amplitude and apex are medians with 16th and 84th percentile errors. The last three columns give the median and the 16th and 84th percentiles over the same draws as the red squares in Fig.~\ref{fig:reflex}.}
\end{table*}

\section{Galactocentric and halo-centric velocities implied by Gaia DR4}
The passage of the Large Magellanic Cloud (LMC) induces a reflex motion of the MW disc relative to the outer stellar halo \citep{pp,yaaqib,chandra,brooks}. To compute the M31 velocity in a halo-centric frame, we add the disc velocity relative to the stellar tracers to the disc-frame M31 velocity, and project the result along and perpendicular to the MW--M31 separation vector. The resulting velocity is that of the M31 disc relative to the MW halo. M33 can also perturb the motion of M31 \citep{m33response}. We have no measured present-day M31 disc--halo velocity offset to apply here. For the line-of-sight dipole fits of \citet{bystrom,li26}, we reverse the sign of the fitted halo motion to obtain the disc velocity towards the stated apex. We sample each study's marginal errors in amplitude, longitude, and latitude independently, limited to physical values for amplitude and latitude.

Table~\ref{tab:reflex} and Fig.~\ref{fig:reflex} present the M31 velocity components in each frame. With all errors propagated, the six outer-halo frames give median $v_t$ between $216$ and $230\,\kms$ and median $v$ between $238$ and $254\,\kms$. To combine the six reflex measurements, we transform each central velocity to a Galactic Cartesian vector $\boldsymbol u_i$ and estimate its covariance $C_i$ from draws of the quoted amplitude and apex errors. In $(U,V,W)$, the weighted reflex motion relative to the halo is $(13.2\pm2.0,-1.7\pm2.0,-19.2\pm2.2)\,\kms$. The weighted reflex vector has an amplitude of $23.3\,\kms$. After propagating the measurement uncertainties, we find a median amplitude of $23.5\,\kms$ (Table~\ref{tab:reflex}). For each Monte Carlo realisation, we perturb the weighted central vector by the inverse-covariance weighted mean of the six sampled Cartesian offsets and apply the resulting reflex correction. After propagating all uncertainties, we obtain for the medians and central 68\% intervals of $v_r$, $v_t$, and $v$ in the MW halo frame $-114\,[-118,-110]$, $218\,[194,265]$, and $246\,[225,289]\,\kms$, respectively. We note that the common-vector fit gives $\chi^2=79.3$ for 15 degrees of freedom, indicating some inconsistency between the individual measurements, and that some of the individual measurements also share underlying data. However, averaging over the individual vectors provides a smaller reflex amplitude than any of the six central estimates ($24$--$40\,\kms$) and gives slightly lower values of $v_t$ and $v$ than most of the individual fits. 

\begin{figure*}[!tp]
\centering
\includegraphics[width=.93\textwidth]{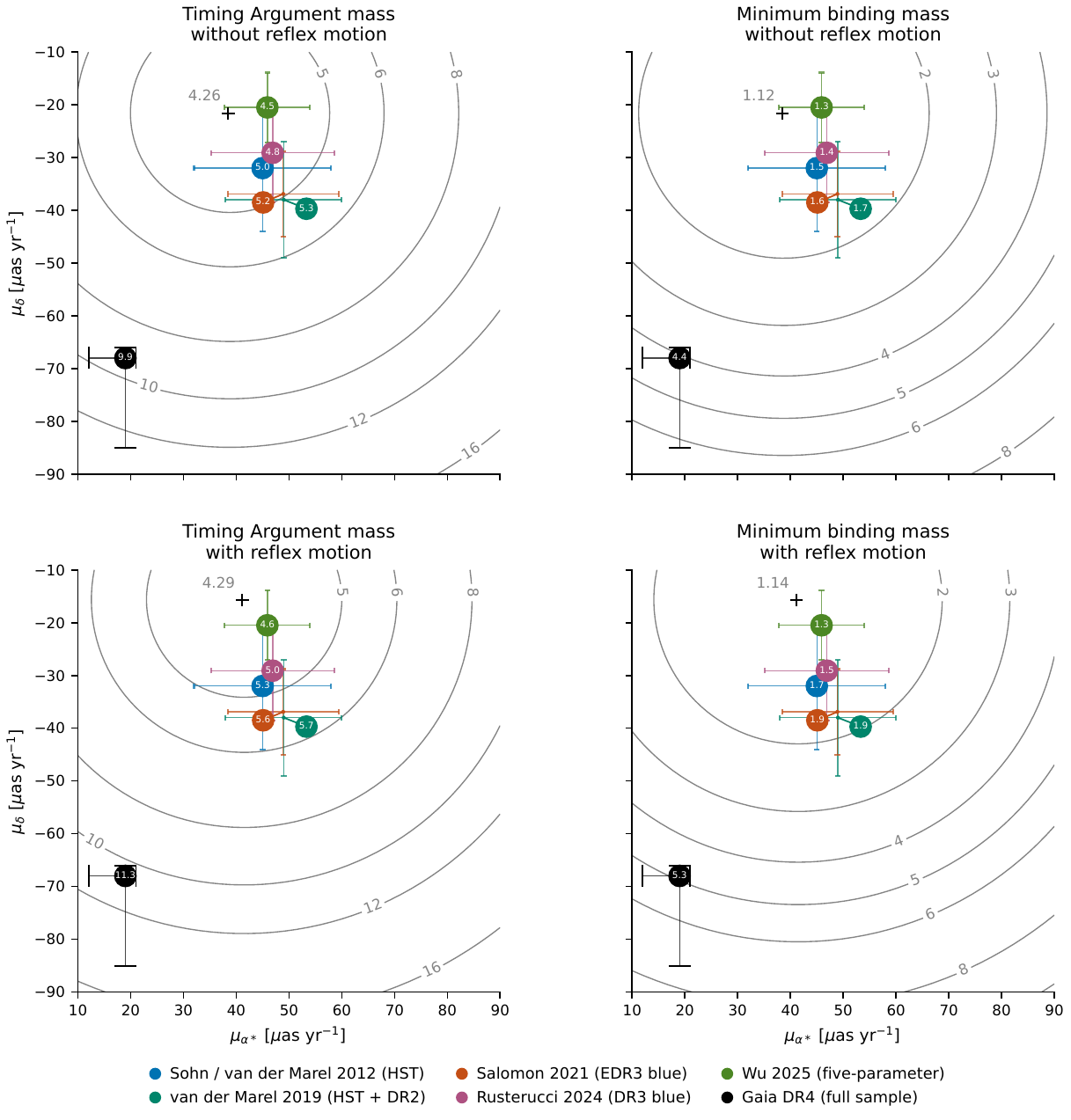}
\caption{Timing Argument mass (left) and minimum binding mass (right) without (top) and with (bottom) accounting for the MW reflex motion. All four panels use the same observed heliocentric proper motions. On each panel, the cross marks a radial orbit in the indicated frame, with its implied mass alongside it. Grey contours give the implied masses in $10^{12}\,M_\odot$ at central input values. The coloured circles give median masses obtained by sampling the plotted proper-motion errors for every set of proper motions. For the nearly coincident HST + DR2 measurement of \citet{VanderMarel-2019} and the EDR3 blue-star measurement of \citet{Salomon-2021}, short lines connect the mass estimates to the measured proper motions. The mass indicated in all four panels use the same Monte Carlo samples for astrometry, distance, line-of-sight velocity, and solar motion. The bottom row also propagates the uncertainty in the weighted MW reflex motion.}
\label{fig:massmaps}
\end{figure*}

\section{Implications for the mass of the Local Group}
Following \citet{VanderMarel-2008}, we model the MW and M31 as two point masses to derive the timing mass and the minimum mass for a bound LG. We use the weighted halo-frame velocity in both mass calculations and give the MW disc-frame results for comparison.

For each proper-motion measurement, we draw $10\,000$ Monte Carlo samples of the quoted uncertainties, together with the uncertainties in distance, line-of-sight velocity, solar position and velocity, and the MW reflex motion, where it is included. For each proper-motion coordinate we draw independent statistical and systematic offsets and add them to the reported central value. For each offset we scale a standard normal deviate by the lower or upper width according to its sign. For the quoted 90\% systematic ranges of \citet{Rusterucci2024}, we divide their widths by 1.645, although we note that treating this systematic error as an independent Gaussian may not be entirely accurate. We also note that we do not account for unreported correlations between coordinates that we treat as independent.

\subsection{The classical Timing Argument}\label{sec:TA}
The classical Timing Argument \citep{Kahn-1959} uses the approach of M31 to infer the dynamical mass of the LG. In the original radial Timing Argument, the MW and M31 initially separate with the expansion of the Universe, before reaching a maximum separation and approaching under the effect of their mutual gravitational attraction. Their present separation and radial velocity then determine the mass required for the pair to reach its observed state at the current age of the Universe. For non-zero angular momentum, the corresponding Kepler orbit starts at a finite pericentre. It is worth noting that the Timing Argument tracks the total mass of the LG, which is assumed to be constant, and only approximately approached by the sum of the two growing halo masses near $z=0$ \citep{timeless}. At $z=0$, the TA mass exceeds the sum of the two $M_{200}$ halo masses by $25^{+9}_{-8}\%$ \citep{timeless}. Cosmological simulations also show substantial scatter in the timing estimate, with LG analogues of the observed kinematics generally having lower masses than the classical estimate \citep{uchuu}.

We use the incoming branch of the bound Kepler solution \citep{VanderMarel-2008,VanderMarel-2012}. We vary $M$ until the elapsed time since the preceding pericentre equals $13.8$ Gyr. For semimajor axis $a$, eccentricity $e$, and eccentric anomaly $\pi<E<2\pi$, this time is $(E-e\sin E)\sqrt{a^3/(GM)}$. We hold the masses and angular momentum constant and omit the cosmological constant \citep[e.g.][]{lambdaTA}, tides, and dynamical friction. For extensions and further simulation calibrations, see \citet{Penarrubia-2016,Hartl-2022} and the review by \citet{review}.

The left column of Fig.~\ref{fig:massmaps} compares the Timing Argument masses for the different M31 proper motions, without (top) and with (bottom) the MW reflex correction. Using the proper-motion errors plotted in the figure, the five previous measurements give median masses in the range of $(4.5$--$5.3)\times10^{12}\,M_\odot$ without the correction and $(4.6$--$5.7)\times10^{12}\,M_\odot$ with the weighted reflex correction. Including statistical and systematic proper-motion errors, the DR4 measurement predicts a median mass that is approximately twice as large: $1.00\,[0.87,1.30]\times10^{13}\,M_\odot$ without the correction and $1.14\,[0.99,1.46]\times10^{13}\,M_\odot$ with it. We note that in the latter case, the implied orbit in the Timing Argument has a pericentre of about $360$ kpc at the central input values, which makes the underlying assumption of an isolated system turning around and collapsing under its own gravity questionable.

\subsection{The minimum mass for a bound Local Group}\label{sec:bound}
While the Timing Argument requires certain assumptions about the orbit, an even simpler calculation gives the minimum mass for a gravitationally bound LG \citep{VanderMarel-2008}. For a combined mass $M$, the orbital energy per unit reduced mass is $\epsilon=v^2/2-GM/r$, which gives a zero-energy threshold of
\begin{equation}
 \mb=\frac{r(v_r^2+v_t^2)}{2G}.
 \label{eq:binding}
\end{equation}
It is worth noting that this simple model ignores the internal binding energy of the two haloes, which can absorb some of the orbital energy during dynamical friction, leading, for example, to the merger of an otherwise unbound orbit. However, with a transverse velocity above $200\,\kms$, both the relative velocity magnitude and the pericentric distance would be large enough that dynamical friction is likely to be negligible.

\begin{figure*}
\centering
\includegraphics[width=\textwidth]{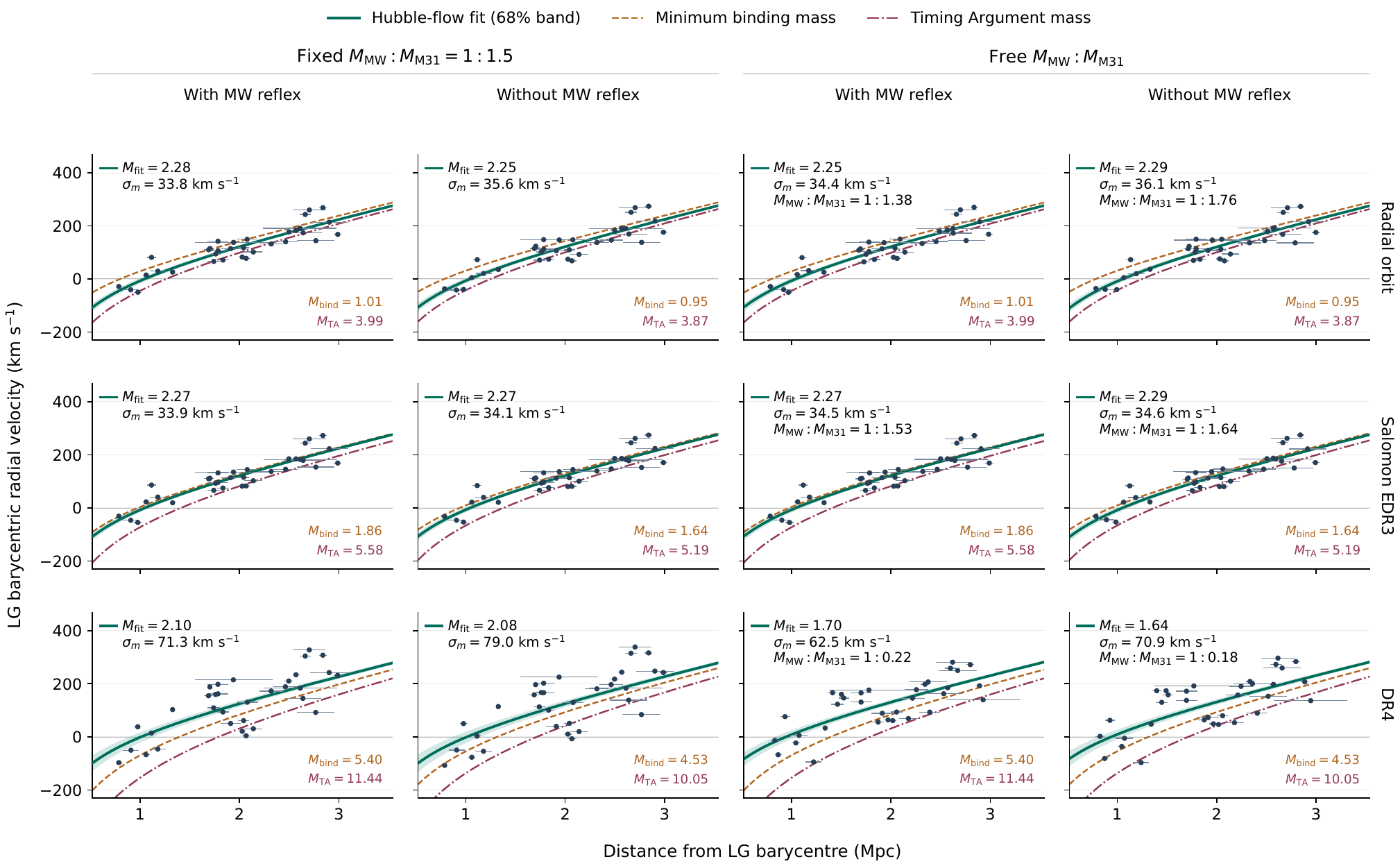}
\caption{The local Hubble flow for the galaxy sample tabulated by
\citet{FlowPenarrubia2014}, assuming a radial MW--M31 orbit in the disc frame
(top), the M31 proper motions of \citet{Salomon-2021} (middle),
or the full-sample Gaia DR4 proper motions (bottom).
The first two columns fix $M_{\rm MW}:M_{\rm M31}=1:1.5$. The last two fit $M_{\rm MW}:M_{\rm M31}=1:X$ with a log-uniform prior on $X$ from 0.1 to 10. Odd columns include the weighted MW reflex correction. Each panel shows the galaxies in the fitted barycentric frame. The solid line and shaded region show the posterior median and central 68\% interval of the mean spherical flow, with $H_0=68.1\,\mathrm{km\,s^{-1}\,Mpc^{-1}}$ assumed throughout. We also show, on each panel, the median mass inferred from the local Hubble flow, intrinsic line-of-sight dispersion, and, where fitted, the posterior median of $M_{\rm MW}:M_{\rm M31}=1:X$. The dashed and dash-dotted lines show the flow curves for the median minimum binding mass and the classical Timing Argument mass, derived independently from the corresponding MW--M31 kinematics. All masses are in $10^{12}\,M_\odot$.}
\label{fig:lg-local-flow}
\end{figure*}

The right column of Fig.~\ref{fig:massmaps} shows the minimum LG masses implied by the different proper-motion measurements, without (top) and with (bottom) the MW reflex correction. The median binding threshold implied by the DR4 proper motions, including the reflex correction and both statistical and systematic errors, is $5.40\times10^{12}\,M_\odot$, with a central 68\% interval of $(4.48$--$7.45)\times10^{12}\,M_\odot$. In the MW disc frame the median (and central 68\% interval) is $4.53\,[3.71,6.38]\times10^{12}\,M_\odot$ with all errors propagated. For the five earlier measurements with the errors plotted in the figure, we derive minimum bound masses in the range of $(1.3$--$1.9)\times10^{12}\,M_\odot$ with the reflex motion, and in the range of $(1.3$--$1.7)\times10^{12}\,M_\odot$ without it.

\subsection{Dynamics of the local Hubble flow}\label{sec:Hubble}
The local Hubble flow provides a separate constraint on the total LG mass through the shape of the velocity--distance relation. The velocities of tracers in different directions also constrain the position and motion of the LG barycentre and hence the mass ratio. Following \citet{FlowPenarrubia2014}, we fit a spherical flow model to the heliocentric line-of-sight velocities of all 33 tracers tabulated by \citet{FlowPenarrubia2014}, fixing $H_0=68.1\,\mathrm{km\,s^{-1}\,Mpc^{-1}}$. We write the mass ratio as $M_{\rm MW}:M_{\rm M31}=1:X$, meaning that the LG barycentre lies at a fraction of $X/(1+X)$ of the way to M31 and moves with the same fraction of M31's relative velocity. Changing $X$ therefore changes both the barycentric distance of each tracer and the barycentric velocity projected along its line of sight. In this way, the variation of this correction across the sky can be used to constrain the MW--M31 mass ratio.

For each tracer we compare the measured line-of-sight velocity with that predicted by the flow model. We model the residual as a Gaussian with variance
$$
s_i^2 = \sigma_{v,i}^2
      + \left(\frac{\partial v_{{\rm los},i}^{\rm pred}}{\partial D_i}
               \,\sigma_{D,i}\right)^2
      + \sigma_m^2,
$$
where $\sigma_{D,i}$ and $\sigma_{v,i}$ are the measurement uncertainties in distance and velocity. The derivative is evaluated at the measured heliocentric distance $D_i$ and accounts for changes in both the predicted radial flow and its projection onto the line of sight. Increasing $\sigma_m$ gives less weight to large residuals, but also lowers the probability density at small residuals through the normalisation factor $1/s_i$. We either fix the mass ratio $X=1.5$, or fit $X$ jointly with the other parameters, with a uniform prior in $\log_{10} X$ over $0.1\leq X\leq10$, and report its marginal posterior. 

In Fig.~\ref{fig:lg-local-flow}, we compare the local Hubble flow inferred assuming a radial orbit (top), assuming the Gaia EDR3 proper motions of \citet{Salomon-2021} (middle), or using the fiducial Gaia DR4 proper motions (bottom). In each case, we use either a fixed mass ratio $M_{\rm MW}:M_{\rm M31}=1:1.5$ or a free ratio $1:X$, and we either include or exclude the reflex motion. Each panel also shows the flow curves corresponding to the median Timing Argument mass and minimum binding mass derived for the same orbit and reflex correction. 

Both a radial orbit and the \citet{Salomon-2021} proper motion give intrinsic velocity dispersions of about $34$--$36\,\kms$, with either free or fixed mass ratios, and slight reductions when the reflex correction is included. When the ratio is fitted, its posterior median ranges from $M_{\rm MW}:M_{\rm M31}=1:1.38$ to $1:1.76$, consistent with independent dynamical mass estimates and with the ordering of the stellar masses. The masses inferred from the local Hubble flow are approximately $2.3\times10^{12}\,M_\odot$ in all four cases for each orbit, above the corresponding minimum binding masses and below the Timing Argument masses.

By contrast, assuming the DR4 proper motions increases the inferred dispersion to $63$--$79\,\kms$ while actually reducing the masses inferred from the Hubble flow. These masses now lie below the corresponding binding thresholds in all four fits. Allowing the mass ratio to vary slightly reduces the dispersion, but places the LG barycentre much closer to the MW. The fitted mass ratios are $M_{\rm MW}:M_{\rm M31}=1:0.22$ with the reflex correction and $1:0.18$ without it, both clearly at odds with the mass ratio or mass ordering of favoured by independent dynamical measurements and the respective stellar masses.

\section{Discussion}
We have considered implications of the fiducial Gaia DR4 proper motions for the MW--M31 velocity vector and for the mass and dynamics of the Local Group. 

We find that even the minimum mass required for a bound LG exceeds the sum of most estimates of the two halo masses \citep[see the compilations in][]{uchuu,future,review, bhM31review}.

In particular, for the MW, satellite motions \citep{Callingham-2019,Li-2020}, rotation curves \citep{Cautun-2020,Karukes-2020}, and globular clusters \citep{Watkins-2019} generally favour a halo mass of approximately $10^{12}\,M_\odot$ \citep[see also][]{wangMWreview}, although some fits to the Galactic disc give substantially lower values \citep{jiaoMW}. Using RR Lyrae and blue horizontal branch stars, \citet{desiMass} measure $M(<80\,{\rm kpc})=6.36^{+0.53}_{-0.48}\times10^{11}\,M_\odot$ and infer $M_{200{\rm c}}=1.19^{+0.14}_{-0.12}\times10^{12}\,M_\odot$. For M31, mass estimates that do not themselves rely on the transverse velocity come from globular clusters \citep{Veljanoski-2014}, the Giant Southern Stream \citep{Fardal-2013}, and the rotation curve \citep{Zhang-2024,wuM31mass}. Fitting the rotation curve to the inner 125 kpc, \citet{Zhang-2024} infer $M_{\rm vir}=1.14^{+0.51}_{-0.35}\times10^{12}\,M_\odot$.

The two central estimates quoted above sum to $2.33\times10^{12}\,M_\odot$, about 43\% of our median binding threshold of $5.40\times10^{12}\,M_\odot$. This comparison is approximate because the MW and M31 estimates use different halo boundaries. The classical Timing Argument applied to the fiducial Gaia DR4 proper motions gives a still larger mass of $1.14\times10^{13}\,M_\odot$, although this comparison is less direct because of the scatter in the timing estimate and the contribution of mass outside the two main haloes \citep{timeless,uchuu}.

We also find that the fiducial DR4 proper motions increase the inferred dispersion of the local Hubble flow from about $34$--$36\,\kms$ to $63$--$79\,\kms$. When the mass ratio is left free, the fits favour an inverted mass ratio of $M_{\rm MW}:M_{\rm M31}\simeq1:0.2$, and all masses inferred from the local Hubble flow fall below the corresponding minimum masses for a bound MW--M31 pair.

Potential further implications of these LG dynamics would include a near certainty that the MW would not merge with M31 \citep{future}. Substantially higher halo masses would also be in conflict with the number of massive satellites expected in the $\Lambda$CDM framework \citep{Boylan-Kolchin-2012,Cautun-2014,tollerudTBTF}. A transverse velocity of $v_t > 200\,\kms$ is also in strong tension with the $\Lambda$CDM prior of $v_t=75^{+65}_{-40}\,\kms$ derived by \citet{uchuu}, conditioned on the observed separation and radial velocity, although that study considered only gravitationally bound pairs, which may not apply if the DR4 proper motions are correct.

To conclude, unless the fiducial proper motions contain a significant error (for which the substantially different proper motions inferred by \cite{dr4} from separate subsamples might provide an indication), they will require us to revisit fundamental assumptions about the mass and the dynamics of the Local Group in the standard cosmological paradigm.

\section*{Acknowledgements}
We thank Peter Johansson and G\'abor R\'acz for helpful comments. This work made use of open-source software, in particular Astropy \citep{astropy2013,astropy2018,astropy2022}, SciPy \citep{scipy2020}, and Matplotlib \citep{matplotlib2007}. T.S.~and J.H.~acknowledge support by Research Council of Finland grants 354905 and 339127. J.H.~acknowledges the support of the Magnus Ehrnrooth Foundation. This work used facilities hosted by the CSC—IT Centre for Science, Finland.

\bibliographystyle{aa}
\bibliography{references}
\end{document}